\documentclass[10pt,journal,twocolumn]{IEEEtran}
\usepackage{amsmath,amssymb,cite,url,array,booktabs,tabularx}
\usepackage{xcolor,graphicx,iftex}
\ifXeTeX
  \usepackage{fontspec}
\else
  \usepackage[T1]{fontenc}
  \usepackage{tgtermes}
\fi
\graphicspath{{figures/}}
\AtBeginDocument{\lefthyphenmin=3\righthyphenmin=3}
\newcommand{\VthP}{V_{\mathrm{th,PGM}}}
\newcommand{\VthE}{V_{\mathrm{th,ERS}}}
\newcommand{\Vth}{V_{\mathrm{th}}}
\newcommand{\VG}{V_{\mathrm{G}}}
\newcommand{\VD}{V_{\mathrm{D}}}
\newcommand{\ID}{I_{\mathrm{D}}}
\newcommand{\Tret}{T_{\mathrm{ret}}}
\newcommand{\tret}{t_{\mathrm{ret}}}
\newcommand{\IREF}{I_{\mathrm{REF}}}
\newcommand{\AlO}{Al$_2$O$_3$}
\newcommand{\IFtop}{\ensuremath{\mathrm{IF}_{\mathrm{top}}}}
\newcommand{\IFbottom}{\ensuremath{\mathrm{IF}_{\mathrm{bottom}}}}
\newcommand{\HZOtop}{\ensuremath{\mathrm{HZO}_{\mathrm{top}}}}
\newcommand{\HZObottom}{\ensuremath{\mathrm{HZO}_{\mathrm{bottom}}}}
\newcommand{\um}{\ensuremath{\mu\mathrm{m}}}

\title{Physics-Informed Neural Operator Surrogate for FeNAND Retention Prediction}
\author{Gyujun~Jeong, Sungwon~Cho, Minji~Shon, Namhoon~Kim, Prasanna~Venkatesan,
Woohyun~Hwang, Kwangyou~Seo, Suhwan~Lim, Wanki~Kim, Daewon~Ha, Rishikesh~Ranade, Kihang~Youn,
Ram~Cherukuri, Yiyi~Wang, Suman~Datta, Asif~Khan, and Shimeng~Yu%
\thanks{This article extends work presented at the 2026 International Compact Modeling Conference (ICMC).}%
\thanks{Gyujun Jeong, Sungwon Cho, Minji Shon, Namhoon Kim, Prasanna Venkatesan, Suman Datta, Asif Khan, and Shimeng Yu are with the School of Electrical and Computer Engineering, Georgia Institute of Technology, Atlanta, GA, USA (e-mail: gjeong35@gatech.edu, shimeng.yu@ece.gatech.edu).}%
\thanks{Woohyun Hwang, Kwangyou Seo, Suhwan Lim, Wanki Kim, and Daewon Ha are with Semiconductor Research and Development, Samsung Electronics Co., Ltd., South Korea.}%
\thanks{Rishikesh Ranade, Kihang Youn, Ram Cherukuri, and Yiyi Wang are with NVIDIA, Santa Clara, CA, USA.}%
}
\begin{document}
\maketitle
\begin{abstract}
Retention analysis of ferroelectric field-effect transistors (FeFETs) requires repeated, computationally expensive technology computer-aided design (TCAD) simulations. We develop a physics-informed neural operator (PINO) surrogate for ferroelectric NAND (FeNAND) with a gate stack of hafnium zirconium oxide (HZO)/Al$_2$O$_3$/HZO. PINO predicts trap occupancies and polarization fields after retention, using TCAD-derived trap capture--emission and polarization equations as training constraints. These constraints, applied up to $10^5$~s, improve threshold-voltage prediction at retention times beyond the $10^3$-s TCAD training range. A separately trained current--voltage (I--V) model converts the predicted state into transfer curves. In blind tests where TCAD retention results were excluded from training, the combined model gives mean absolute threshold-voltage errors of 7.1~mV for erased (ERS) and 6.8~mV for programmed (PGM) states. Data-only Fourier neural operator (FNO) predictions lead to large threshold errors or thresholds outside the read range. GPU prediction provides a speedup of $>10^6$ over TCAD retention-and-read simulations. A Verilog-A implementation reproduces the I--V model predictions in a SPICE simulator. This framework provides a faster route to retention analysis in early-stage FeNAND studies.
\end{abstract}

\section{Introduction}
\label{sec:intro}

\IEEEPARstart{F}{erroelectric} NAND (FeNAND), which uses ferroelectric field-effect transistors (FeFETs) based on hafnium zirconium oxide (HZO), is a promising alternative to charge-trap vertical NAND because it can be programmed at lower voltages~\cite{yoon2022nand,venkatesan2025scaling}. Reliable storage requires the programmed (PGM) and erased (ERS) states to remain distinguishable during retention. Changes in trapped charge and polarization can shift the threshold voltage ($\Vth$) and alter the memory window (MW)~\cite{gong2016retention}. Unlike FeFETs for logic-compatible embedded nonvolatile memory, which store data mainly in the ferroelectric polarization, FeNAND cells also use charge injection and trapping in the gate stack to enlarge the MW. Detrapping of this charge during retention is a major cause of $\Vth$ shift and MW loss~\cite{jeong_conf,kim2025midil}.

Technology computer-aided design (TCAD) connects trap charge and polarization in the gate stack to FeFET transfer characteristics. These calculations solve the coupled electrostatic and transport equations on a device mesh. Evaluating different retention times and temperatures requires repeated retention and read simulations, making detailed retention prediction computationally expensive.

Surrogate models trained on TCAD data can evaluate new conditions rapidly and reduce the need for repeated TCAD simulations~\cite{jeong2021bridging,wong2020tcadml}. Surrogates that predict only terminal characteristics do not resolve the internal device state. Mesh-based and physics-informed TCAD surrogates address parts of these limitations~\cite{jang2023gnn,popryho2026mesh,lu2025pinn,jeong2026pinn}. This work focuses on predicting trap charge and polarization beyond the retention times covered by the TCAD training data.

Neural operators learn mappings between functions, such as spatial distributions of charge or polarization~\cite{li2020fno}. Adding physics constraints to the training loss of a Fourier neural operator (FNO) gives a physics-informed neural operator (PINO)~\cite{li2024pino}. Our conference paper~\cite{jeong_conf} introduced a PINO surrogate that predicted field maps and transfer curves of one FeFET from the HZO thickness, retention temperature, and retention time. This work extends~\cite{jeong_conf} in four ways:
\begin{enumerate}
\setlength{\itemsep}{0pt}
\item PINO predicts the trap occupancies and polarization of both ERS and PGM on the native TCAD mesh, instead of ERS-only field maps on the interpolated regular grid of~\cite{jeong_conf}.
\item The physics constraints are the TCAD-derived trap capture--emission and polarization equations, coupled through a linearized Poisson equation. They replace the Poisson-residual and monotonicity losses of~\cite{jeong_conf}.
\item PINO extrapolates the device state in retention time, from TCAD training results up to $10^3$~s to $10^5$~s. In~\cite{jeong_conf}, predictions were interpolated within the TCAD training times of up to $10^4$~s.
\item A current--voltage \mbox{(I--V)} model converts the predicted state into transfer curves. Its Verilog-A implementation, which~\cite{jeong_conf} did not include, is verified in Spectre for static read simulation, a step toward circuit-level simulation.
\end{enumerate}

\section{FeFET TCAD Model and Retention Analysis}
\label{sec:tcad}
\begin{figure}[!t]
\centering
\includegraphics[width=\columnwidth]{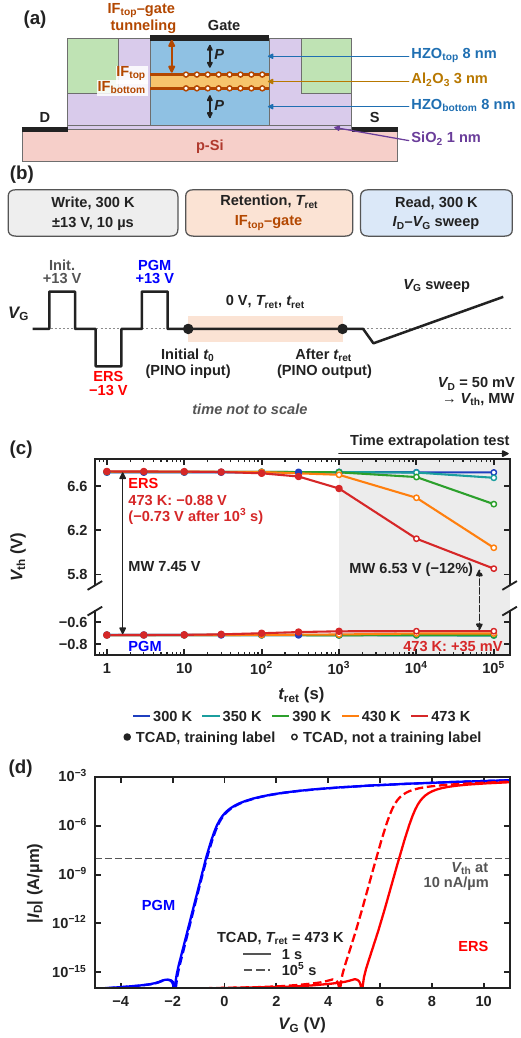}
\caption{TCAD device structure, operation, and retention. (a)~HZO/\AlO/HZO FeFET cross-section with traps at the top/bottom ferroelectric/dielectric (FE/DE) interfaces (\IFtop{}/\IFbottom{}) and polarization $P$ in both HZO layers. During retention, \IFtop{}--gate tunneling changes the \IFtop{} trap charge, which alters $P$ through the field. (b)~Write--retention--read sequence, with trap occupancies and polarization fixed during the 300-K read sweep. (c)~$\VthE$ and $\VthP$ during retention at $\Tret$ = 300--473~K. (d)~$\ID$--$\VG$ at 300~K after retention at 473~K for 1~s and 10$^5$~s.}
\label{fig:device}
\end{figure}

\subsection{Device Structure and Operation}
Fig.~\ref{fig:device}(a) shows a two-dimensional Si FeFET with a 26-nm gate and a 1-nm SiO$_2$ channel interfacial layer. The overlying gate stack is HZO (8~nm)/Al$_2$O$_3$ (3~nm)/HZO (8~nm), following the structure in~\cite{shon2025interlayer}. HZO forms the ferroelectric (FE) layers, and Al$_2$O$_3$ forms the middle dielectric (DE) interlayer. The top and bottom FE/DE interfaces of the Al$_2$O$_3$ interlayer are denoted \IFtop{} and \IFbottom{}, respectively. \IFtop{} and \HZOtop{} are on the gate side, and \IFbottom{} and \HZObottom{} are on the channel side. The DE interlayer stores trapped charge at these interfaces, enlarging the MW~\cite{shon2025interlayer,venkatesan2024disturb}.
This charge screens the depolarization field. Its relaxation during retention couples detrapping and depolarization~\cite{jeong_conf,kim2025midil}. TCAD simulations are performed using Sentaurus Device W-2024.09-SP1~\cite{sdevice2024}. The FE layers use a quasistatic Preisach model with remanent and saturation polarizations of 10 and 11~$\mu$C/cm$^2$ and a coercive field of 1~MV/cm.

Temperature-dependent charge exchange between \IFtop{} and the gate is modeled using phonon-assisted nonlocal tunneling. The resulting trap-charge changes alter the electric field and FE polarization, as illustrated in Fig.~\ref{fig:device}(a). The Preisach parameters are fixed across temperatures. Both interfaces have donor-like and acceptor-like traps 2.5 and 1.0~eV below the conduction-band edge, respectively, with capture cross sections of $10^{-13}$~cm$^2$. Their density is calibrated to the measured MW~\cite{venkatesan2024disturb}. After writing, the \IFtop{} trap charge is $+1.7$~$\mu$C/cm$^2$ for ERS and $-0.6$~$\mu$C/cm$^2$ for PGM, and \IFbottom{} holds the same charge with the opposite sign.

At 300~K, 10-$\mu$s write pulses of $\pm13$~V follow the symmetric write condition of the measured 8/3/8 FeFET~\cite{venkatesan2024disturb}. An initialization pulse ($+13$~V) sets the device to a reference PGM state. In this device, the positive pulse writes the low-$\Vth$ PGM state, and the negative pulse writes the high-$\Vth$ ERS state, as shown in Fig.~\ref{fig:device}(b). ERS is written from the PGM state, and PGM from the ERS state. Each retention simulation starts from the state after the corresponding write pulse and proceeds at $\Tret$ with all terminals grounded.
Transfer curves are calculated at 300~K with trap occupancies and polarization fixed after cooling to exclude read disturb. The gate voltage $\VG$ is swept from $-5$ to $+11$~V at $\VD=50$~mV, with source and body grounded.

\subsection{$\Vth$ Extraction and Retention Behavior}
$\Vth$ is the gate voltage at a constant drain current $\ID$ of 10~nA/\um\ ($\VD=50$~mV), which lies in the exponential subthreshold region of every read curve. Both states use the same reference current,
\begin{equation}
|\ID^{\mathrm{PGM}}(\VthP)|=|\ID^{\mathrm{ERS}}(\VthE)|
=\IREF=10~\mathrm{nA}/\mu\mathrm{m}.
\label{eq:threshold}
\end{equation}
$\Vth$ is extracted using piecewise cubic Hermite interpolation (PCHIP) of log-current magnitude~\cite{fritsch1984monotone}. The MW is $\VthE-\VthP$.
At 473~K, $\VthE$ decreases by 0.88~V between 1 and $10^5$~s, while $\VthP$ shifts by only $+35$~mV, as shown in Fig.~\ref{fig:device}(c). Fig.~\ref{fig:device}(d) shows the corresponding leftward shift of the ERS transfer curve, while the PGM curve changes little. The MW reduction from 7.45 to 6.53~V is therefore dominated by the ERS $\Vth$ shift. This asymmetry is simulated without fitting to measured retention, but a larger loss in the high-$\Vth$ state has also been measured in HZO FeFETs~\cite{ni2018interlayer,kim2025midil}.

\section{Physics-Informed Neural Operator}
\label{sec:pino}
\begin{figure}[!t]
\centering
\includegraphics[width=\columnwidth]{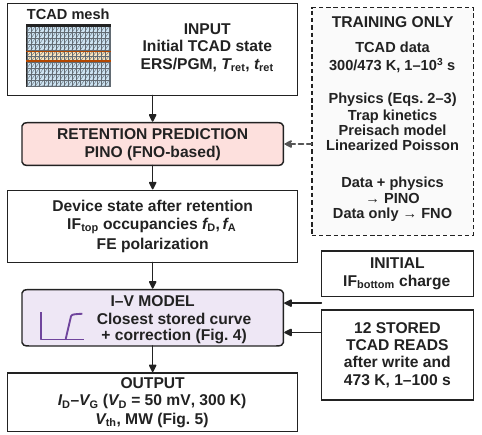}
\caption{Framework for retention and I--V prediction using PINO. Inputs and outputs of PINO (red) and the I--V model (purple). $f_\mathrm{D}$/$f_\mathrm{A}$: donor/acceptor electron trap occupancies.}
\label{fig:pino}
\end{figure}
\begin{table}[!t]
\caption{Training and Evaluation Conditions}
\label{tab:conditions}
\centering
\footnotesize
\setlength{\tabcolsep}{4pt}
\begin{tabularx}{\columnwidth}{@{}>{\raggedright\arraybackslash}p{0.43\columnwidth}>{\raggedright\arraybackslash}Xc@{}}
\toprule
Purpose & $\Tret$ (K) & $\tret$ (s) \\
\midrule
\multicolumn{3}{@{}l}{\textit{PINO/FNO training}} \\
TCAD retention results & 300, 473 & $1$--$10^3$ \\
Initial TCAD states & 300, 350, 390, 410, 430, 450, 473 & Initial only \\
\midrule
\multicolumn{3}{@{}l}{\textit{Evaluation beyond TCAD training times}} \\
PINO vs. data-only FNO (validation) & 390, 430 & $10^4$, $10^5$ \\
I--V model (validation) & 300, 350, 390, 430, 473 & $10^4$, $10^5$ \\
Blind test & 410, 450 & $10^4$, $10^5$ \\
\bottomrule
\end{tabularx}
\vspace{2pt}

\parbox{\columnwidth}{\scriptsize TCAD retention results are the 11 saved states from 1 to 10$^3$~s.}
\end{table}
\begin{table}[!t]
\caption{Inputs and Outputs of PINO, FNO, and I--V Models}
\label{tab:models}
\centering
\footnotesize
\setlength{\tabcolsep}{2pt}
\begin{tabularx}{\columnwidth}{@{}>{\raggedright\arraybackslash}p{0.15\columnwidth}>{\raggedright\arraybackslash}X>{\raggedright\arraybackslash}p{0.20\columnwidth}>{\centering\arraybackslash}p{0.16\columnwidth}@{}}
\toprule
Model & Input & Output & Physics constraints \\
\midrule
PINO & Initial TCAD state, memory state (ERS/PGM), $\Tret$, $\tret$ & \IFtop{} $f_\mathrm{D},f_\mathrm{A}$ and FE polarization & $\checkmark$ \\
Data-only FNO & Same as PINO & Same as PINO & $\times$ \\
I--V model & From PINO: \IFtop{} $f_\mathrm{D},f_\mathrm{A}$ and FE polarization\par\smallskip Initial state: \IFbottom{} charge\par\smallskip Read bias: $\VG$ ($\VD=50$~mV, 300~K fixed)\par\smallskip Stored TCAD transfer curve & $\ID \rightarrow$\par $\Vth$, MW (extracted) & $\times$ \\
\bottomrule
\end{tabularx}
\vspace{2pt}

\parbox{\columnwidth}{\scriptsize $\checkmark$/$\times$: physics constraints used/not used in training.}
\end{table}

Fig.~\ref{fig:pino} shows the framework. PINO predicts \IFtop{} trap occupancies and FE polarization after retention. The separately trained I--V model, described in Section~\ref{sec:reader}, converts this state and the read bias into transfer curves, from which $\Vth$ and MW are extracted.

\subsection{Inputs, Outputs, and Network}
Trap occupancy is the fraction of trap sites occupied by electrons. PINO predicts donor and acceptor trap occupancies, $f_\mathrm{D}$ and $f_\mathrm{A}$, at \IFtop{} and the polarization vector ($P_x$, $P_y$) in each FE mesh triangle. Together, these quantities form the device state. Initial TCAD inputs include polarization, electric field, electrostatic potential, conduction-band edge, Preisach history, occupancies, and exchange rates. The model also receives the memory state (ERS or PGM), retention temperature $\Tret$, and retention time $\tret$, expressed as $\tau=\log_{10}(\tret/1~\mathrm{s})$. Initial TCAD states at all seven temperatures provide the starting conditions for retention prediction. TCAD retention results used for training are limited to 300 and 473~K through $10^3$~s, as listed in Table~\ref{tab:conditions}. Models are evaluated beyond $10^3$~s at validation and blind-test conditions. Validation TCAD results were used during model development, whereas blind-test TCAD retention results at 410 and 450~K were not used for training or model fitting. Only the initial TCAD states and the physics constraints at these temperatures were used in training.

A Fourier neural operator (FNO) learns function-to-function mappings between spatial field distributions through Fourier kernels~\cite{li2020fno}. This formulation suits retention prediction, which maps initial gate-stack fields and retention conditions to the device state after retention. The FNO is implemented using the NVIDIA PhysicsNeMo\texttrademark{} framework~\cite{physicsnemo}. Its $13\times22$ rectangular grid has one cell per rectangle of the gate-stack TCAD mesh, and the predicted device state is mapped back to that mesh. The model uses four width-32 Fourier layers as in~\cite{li2020fno}, with $8\times12$ modes covering nearly the full grid spectrum. Table~\ref{tab:models} summarizes model inputs and outputs. Predicted changes are zero at the initial time, and a bounded mapping keeps trap occupancies between zero and one.

\subsection{Physics Constraints}
The physics constraints are simplified forms of the TCAD equations~\cite{sdevice2024} for electrostatics, trap kinetics, and polarization. During training, predicted trap occupancies and FE polarization are used to calculate the gate-stack potential through Poisson's equation linearized about the initial TCAD state:
\begin{equation}
\begin{aligned}
\Delta\phi&=M_Q\Delta Q_\mathrm{it}+M_P\Delta P,\\
\Delta Q_{\mathrm{it},j}&=qN_\mathrm{it}\Delta[(1-f_{\mathrm D,j})-f_{\mathrm A,j}],\\
E&=E_0-\nabla\Delta\phi.
\end{aligned}
\label{eq:estat}
\end{equation}
Here, $\Delta\phi$ and $\Delta P$ are changes in potential and polarization from the initial TCAD state. At \IFtop{} mesh node $j$, $\Delta Q_{\mathrm{it},j}$ is the trap-charge density change, $N_\mathrm{it}$ is the density of each trap type, and $q$ is the elementary charge. The precomputed matrices $M_Q$ and $M_P$ convert $\Delta Q_\mathrm{it}$ and $\Delta P$ into $\Delta\phi$. The FE field $E$ follows from $\Delta\phi$ and the initial FE field $E_0$. The linearization reduces the cost of electrostatic calculations during training. Up to $10^5$~s, the linearization error in the \IFtop{} potential is at most 0.6~mV, negligible compared with the retention shift of up to 448~mV.

TCAD solves Poisson's equation together with the trap and polarization models. PINO predicts $f_j$ and $P$ instead, and the physics constraints require these predictions to satisfy the trap and polarization models with $\Delta\phi$ and $E$ from Eq.~(\ref{eq:estat}):
\begin{subequations}
\label{eq:state}
\begin{align}
\frac{df_j}{d\tret}&=c_j(\Tret,\Delta\phi)(1-f_j)-e_j(\Tret,\Delta\phi)f_j,\label{eq:kinetics}\\
\Delta P&=\mathcal{P}(E)-\mathcal{P}(E_0),\label{eq:preisach}
\end{align}
\end{subequations}
where $f_j$ denotes either $f_{\mathrm D,j}$ or $f_{\mathrm A,j}$, and $c_j$ and $e_j$ are the capture and emission rates (s$^{-1}$) for electron exchange between \IFtop{} traps and the gate. The rates $c_j$ and $e_j$ are calculated during training from $\Tret$ and the \IFtop{}--gate conduction-band profile shifted by $\Delta\phi$, using the same phonon-assisted nonlocal tunneling model as TCAD. The rate magnitude is fitted once to the TCAD rates at 300 and 473~K before training. The Preisach response $\mathcal{P}$ uses the initial switching history.

\begin{figure}[!t]
\centering
\includegraphics[width=\columnwidth]{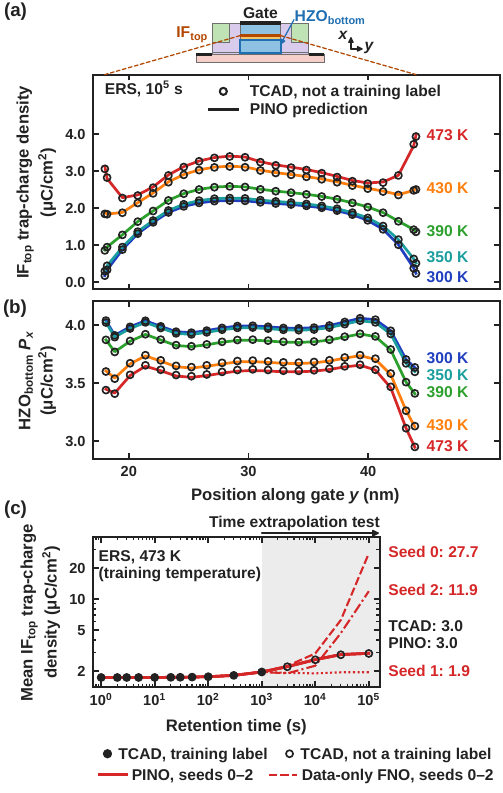}
\caption{TCAD results and predictions of the ERS device state. (a)~\IFtop{} trap-charge density, calculated from $f_\mathrm{D}$ and $f_\mathrm{A}$, and (b)~layer-averaged normal polarization $P_x$ of \HZObottom{} along the gate, after 10$^5$~s at five temperatures. (c)~Mean \IFtop{} trap-charge density, the gate average of the (a) profile, versus retention time at 473~K for PINO and data-only FNO from three training runs with random seeds 0, 1, and 2. Values at right are at 10$^5$~s. Beyond 10$^3$~s, data-only FNO results differ between training runs, whereas all three PINO runs agree with TCAD, because the physics constraints guide training where no training label exists.}
\label{fig:state}
\end{figure}

\subsection{Training and Device-State Prediction}
PINO training combines TCAD data fitting with physics losses given by the residuals of Eqs.~(\ref{eq:kinetics}) and (\ref{eq:preisach}):
\begin{equation}
\begin{aligned}
\mathcal{L}&=\mathcal{L}_{\mathrm{data}}+w_{\mathrm{trap}}\mathcal{L}_{\mathrm{trap}}+w_{\mathrm{pol}}\mathcal{L}_{\mathrm{pol}},\\
\mathcal{L}_{\mathrm{trap}}&=\mathrm{MSE}\Big[\frac{df_j}{d\tret}-c_j(1-f_j)+e_jf_j\Big],\\
\mathcal{L}_{\mathrm{pol}}&=\mathrm{MSE}\big[\Delta P-\mathcal{P}(E)+\mathcal{P}(E_0)\big],
\end{aligned}
\label{eq:loss}
\end{equation}
where MSE is the mean-square error over mesh locations, retention times, and conditions, with each residual normalized to be dimensionless. The residuals use $f_j$ and $P$ predicted by PINO, with $c_j$, $e_j$, and $E$ calculated from the predicted state through Eq.~(\ref{eq:estat}). PINO uses $w_{\mathrm{trap}}=w_{\mathrm{pol}}=1$ after a 2000-step warm-up. The first 1000 steps use $\mathcal{L}_{\mathrm{data}}$ alone so that the physics losses are not applied to untrained predictions, and the weights then increase linearly to 1. Data-only FNO uses $w_{\mathrm{trap}}=w_{\mathrm{pol}}=0$. The data loss is the MSE between predicted trap occupancies, polarization, and calculated potential and TCAD training results, normalized by their training-data variances.

The physics losses are applied from $10^{-6}$ to $10^5$~s at all seven temperatures without TCAD retention results. Thus late-time prediction extends beyond the TCAD training times but remains within the physics-constrained range.

PINO and data-only FNO differ only in the physics-loss weights. Each model is trained three times with different random seeds. In each training run, PINO and data-only FNO use the same architecture, inputs, initial weights, and 32,000 Adam steps, and the final trained model is evaluated.

As shown in Fig.~\ref{fig:state}(a), PINO reproduces the \IFtop{} trap-charge density profile at $10^5$~s, two decades beyond the TCAD training times. The PINO prediction shown has a maximum pointwise error of 2.3\% of the TCAD value, at 473~K. Between 1 and $10^5$~s at 473~K, the added positive \IFtop{} charge strengthens the depolarizing field in \HZObottom{} from 0.40 to 0.52~MV/cm and weakens it in \HZOtop{} from 0.41 to 0.10~MV/cm. Fig.~\ref{fig:state}(b) therefore shows the corresponding depolarization of \HZObottom{}. PINO predicts the \HZObottom{} $P_x$ profile along the gate with a maximum pointwise error of 0.3\% of the TCAD value, at 473~K. The following comparison evaluates how this state accuracy affects $\Vth$.

\section{Comparison of PINO and Data-Only FNO}
\label{sec:comparison}

We compare PINO with data-only FNO in Table~\ref{tab:comparison} to evaluate the benefit of physics constraints for retention prediction. To compare only the predicted device states, all retention models use the same numerical read model to calculate transfer curves.
\begin{table}[!t]
\caption{$\Vth$ Accuracy and Cost of Retention Models}
\label{tab:comparison}
\centering
\footnotesize
\setlength{\tabcolsep}{3pt}
\begin{tabularx}{\columnwidth}{@{}>{\raggedright\arraybackslash}Xrrr@{}}
\toprule
Model & \shortstack{Validation\\390/430 K\\MAE (mV)} & \shortstack{Blind test\\410/450 K\\MAE (mV)} & \shortstack{Wall\\time} \\
\midrule
\multicolumn{4}{@{}l}{PINO vs. data-only FNO}\\
PINO & 4.0 & 6.3 & $\sim$1~ms\\
Data-only FNO & 1481.1 & 1800.4$^{\mathrm a}$ & $\sim$1~ms\\
\addlinespace[3pt]
\multicolumn{4}{@{}l}{Baseline retention models}\\
Numerical retention model & 3.1 & 5.6 & $\sim$400~s\\
Log-time extrapolation & 131.7 & 147.7 & $\sim$0.1~ms\\
Constant extrapolation & 230.0 & 332.6 & $\sim$0.1~ms\\
\bottomrule
\end{tabularx}
\vspace{2pt}

\parbox{\columnwidth}{\scriptsize ERS $\Vth$ MAE after $10^4$ and $10^5$~s, against TCAD. PINO/FNO values cover three training runs. $^{\mathrm a}$Over the 9 of 12 predictions with a threshold. The other 3 have $\Vth$ outside the $\VG$ range of $-5$ to $+11$~V. Wall time is for one retention condition and excludes one-time setup cost. PINO and numerical-model times include one read and are from Fig.~\ref{fig:deploy}(c). Extrapolation times are for the state only and use one CPU thread.}
\end{table}

\subsection{Numerical Read and Baseline Retention Models}
The numerical read model calculates $\ID$ from the predicted state and the initial \IFbottom{} charge. It solves the nonlinear Poisson equation directly, without running TCAD or a neural network. Quasi-Fermi potentials and mobility are taken from stored TCAD read simulations at the training conditions, using the one with the most similar device state. With the TCAD device state as input, the numerical read model reproduces TCAD $\Vth$ with mean absolute errors (MAEs) of 1.8 and 1.6~mV at the validation and blind-test conditions.

The numerical retention model integrates the trap-kinetics and Preisach models of Eq.~(\ref{eq:state}) in time and solves the nonlinear Poisson equation at each step, without a neural network. Two baselines extrapolate the TCAD device state at each mesh node beyond $10^3$~s. Log-time extrapolation continues the 300--$10^3$~s trend linearly in log time. Constant extrapolation keeps the $10^3$-s state. Both interpolate the change from the initial state in $1/T$ between 300 and 473~K.

\subsection{Validation and Blind-Test Results}
Both ERS and PGM are evaluated after $10^4$ and $10^5$~s at the validation (390 and 430~K) and blind-test (410 and 450~K) conditions in Table~\ref{tab:conditions}. All errors, including $\Vth$ MAE, are measured against TCAD and averaged over three training runs.

At the validation conditions, PINO gives a mean ERS $\Vth$ MAE of 4.0~mV, compared with 1481.1~mV for data-only FNO in Table~\ref{tab:comparison}, and is better in all three training runs. Averaged over both FE layers and three training runs, the polarization error is 0.09\% of the TCAD value for PINO and 7.1\% for data-only FNO. The numerical retention model gives slightly lower $\Vth$ error than PINO but takes more than $10^5$ times longer to compute the state and its transfer curve.

At the blind-test conditions, PINO gives a mean ERS $\Vth$ MAE of 6.3~mV, with a maximum error of 13.2~mV at 450~K after $10^5$~s. Three of the 12 data-only FNO ERS predictions have $\Vth$ outside the $\VG$ range of $-5$ to $+11$~V. For PGM, PINO and data-only FNO give MAEs of 4.5 and 193.7~mV.

The data-only FNO error does not come from the network architecture, which PINO shares. Data-only FNO fits the TCAD training results more closely than PINO, with a final data loss more than 30 times lower, but these results cover only 300 and 473~K up to $10^3$~s. As shown in Fig.~\ref{fig:state}(c), all three data-only FNO runs follow TCAD at 473~K up to $10^3$~s and then diverge in different directions, whereas PINO follows TCAD to $10^5$~s. The training results alone therefore do not determine the late-time state, and data-only FNO states violate the trap-kinetics equation by more than $10^9$ times the PINO residual outside the training range. The physics constraints supply this missing information and improve the predicted device state and its $\Vth$ at temperatures and retention times outside the TCAD training range.

\section{I--V Model}
\label{sec:reader}
\begin{figure}[!t]
\centering
\includegraphics[width=\columnwidth]{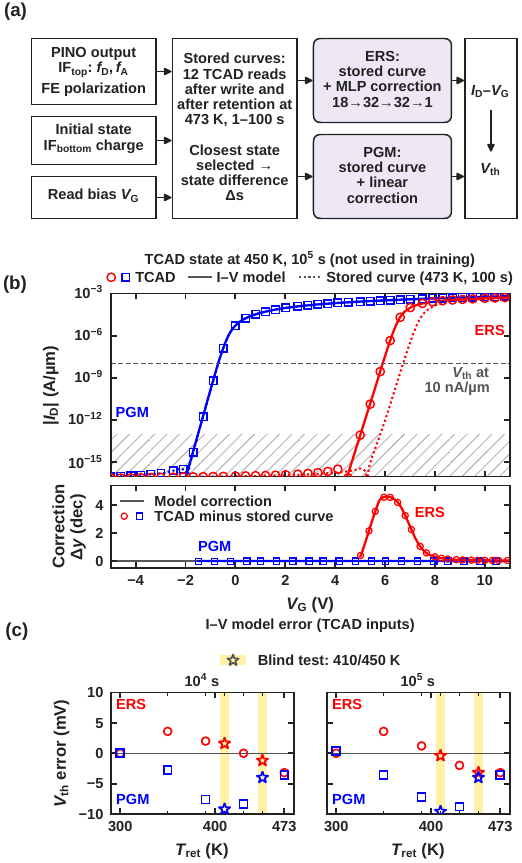}
\caption{I--V model. (a)~The model predicts a transfer curve from the device state and gate bias by correcting a stored TCAD transfer curve. (b)~TCAD, predicted, and selected stored transfer curves with TCAD state inputs at 450~K after 10$^5$~s (blind-test condition). The lower panel shows the model correction $\Delta y$ of Eq.~(\ref{eq:correction}) and the TCAD-minus-stored difference at each $\VG$. Hatching marks currents below the 10$^{-13}$-A/\um\ numerical floor. (c)~Signed $\Vth$ error for 20 validation and eight blind-test TCAD input states after 10$^4$~s (left) and 10$^5$~s (right). Yellow bands and stars mark the 410/450-K blind test.}
\label{fig:reader}
\end{figure}

\subsection{Device-State Inputs and Stored Curves}
The I--V model in Fig.~\ref{fig:reader}(a) receives the device state from PINO, together with initial \IFbottom{} charge. Temperature and retention time are not direct inputs.

The I--V model does not calculate the transfer curve from scratch. It starts from the closest stored TCAD transfer curve and predicts how the difference in device state changes this curve. The stored curves are ERS and PGM read simulations immediately after writing and after retention at 473~K for 1, 3, 10, 30, and 100~s, 12 curves in total. The closest curve has the smallest normalized difference between its device state and the predicted state. At each $\VG$, the correction uses the state difference, $\VG$, and the stored-curve current and its $\VG$ derivative.

\subsection{Stored-Curve Correction and Fitting}
The predicted transfer curve is
\begin{equation}
\ID(\VG)\approx I_{\mathrm{stored}}(\VG)\cdot10^{\Delta y(\Delta\mathbf{s},\VG)},
\label{eq:correction}
\end{equation}
where $I_{\mathrm{stored}}$ is the current of the selected stored TCAD curve and $\Delta\mathbf{s}$ denotes 11 state-difference features, so $\Delta y$ is the correction to the stored curve in decades. The models compute $\Delta y$ in the transformed current $y(I)=\sinh^{-1}(I/I_{\mathrm{floor}})/\ln10$ with $I_{\mathrm{floor}}=10^{-13}$~A/\um, which matches Eq.~(\ref{eq:correction}) above $I_{\mathrm{floor}}$ and keeps currents below $I_{\mathrm{floor}}$ linear. ERS uses an $18\to32\to32\to1$ multilayer perceptron (MLP). Its 18 inputs are $\VG$, $I_{\mathrm{stored}}$ and its $\VG$ derivative, four polarization values of the stored state, and the 11 features of $\Delta\mathbf{s}$. These features are the \IFtop{} trap charge (4), FE polarization (4), and linearized channel-potential change (3) at a subthreshold $\VG$, at $\Vth$, and at the maximum $\VG$ of 11~V. ERS computes $\Delta y$ with the MLP. PGM uses a single linear layer in $\Delta\mathbf{s}$ because the small PGM state change gives an almost linear current response.

The I--V models are fitted to 102 numerical read-model curves. Thirty use TCAD states up to 100~s at 300 and 473~K, and 72 use numerical retention-model states up to $10^5$~s at 350, 430, and 473~K, including the 430-K validation temperature. The ERS MLP is trained on current and $\Vth$ errors, and the PGM weights are fitted by linear least squares. Late-time TCAD validation and blind-test states are excluded from fitting.

\subsection{Accuracy with TCAD Inputs}
To evaluate the I--V model accuracy alone, TCAD device states are used as its inputs instead of PINO predictions. Fig.~\ref{fig:reader}(b) compares blind-test transfer curves at 450~K after $10^5$~s. The ERS correction peaks at 4.6~decades near $\VG=6.1$~V, where the stored curve is still subthreshold, and follows the TCAD-minus-stored difference to within 0.04~decade above the numerical current floor. The PGM correction stays below 0.01~decade because the PGM state changes little. Across the 20 validation and eight blind-test TCAD input states in Fig.~\ref{fig:reader}(c), ERS and PGM $\Vth$ MAEs are 1.9 and 4.6~mV in validation tests and 1.6 and 6.7~mV in blind tests, and all errors are below 10~mV.

\section{Combined Prediction and Verilog-A Implementation}
\label{sec:pipeline}
\label{sec:deploy}
\begin{figure}[!t]
\centering
\includegraphics[width=\columnwidth]{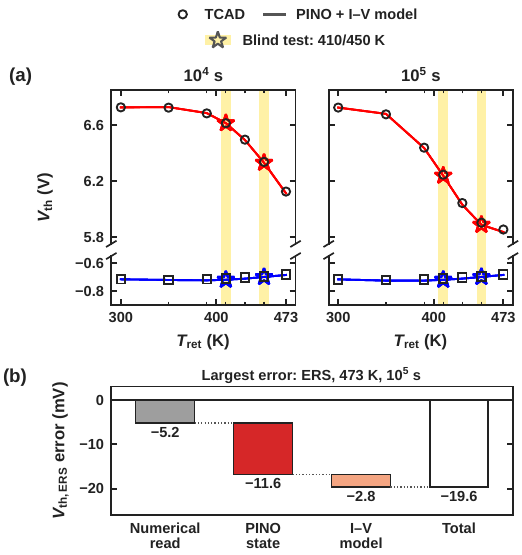}
\caption{Threshold-voltage prediction by the combined model. (a)~TCAD and predictions from three training runs after 10$^4$~s (left) and 10$^5$~s (right), with equal scales across each ERS/PGM axis break. Yellow bands and stars mark the 410/450-K blind test. (b)~Signed $\Vth$ error contributions for the largest-error ERS case at 473~K and 10$^5$~s.}
\label{fig:pipeline}
\end{figure}

\subsection{Combined Prediction Accuracy}
The combined model applies the I--V model to the state predicted by each of the three PINO training runs. Fig.~\ref{fig:pipeline}(a) compares its predictions with TCAD after $10^4$ and $10^5$~s at the five I--V model validation temperatures in Table~\ref{tab:conditions} (60 curves) and at the 410/450-K blind test (24 curves, stars). ERS and PGM $\Vth$ MAEs are 5.8 and 4.5~mV in validation tests and 7.1 and 6.8~mV in blind tests, with maximum errors of 19.6 and 9.6~mV. The corresponding MW MAEs are 6.2 and 6.4~mV, with a maximum of 16.8~mV. Unlike Table~\ref{tab:comparison}, which uses the numerical read model, these errors include I--V model error. Over TCAD currents $|\ID|\ge10^{-13}$~A/\um, the maximum per-curve log-current MAE is 0.033~decade, and the maximum root-mean-square current error is 0.65\% of the TCAD current at $\VG=11$~V.

Fig.~\ref{fig:pipeline}(b) separates the $-19.6$~mV error of the largest-error ERS case, at 473~K and $10^5$~s, into $-11.6$~mV from PINO state prediction, $-5.2$~mV from the numerical read model, and $-2.8$~mV from the I--V model.

\begin{figure}[!t]
\centering
\includegraphics[width=\columnwidth]{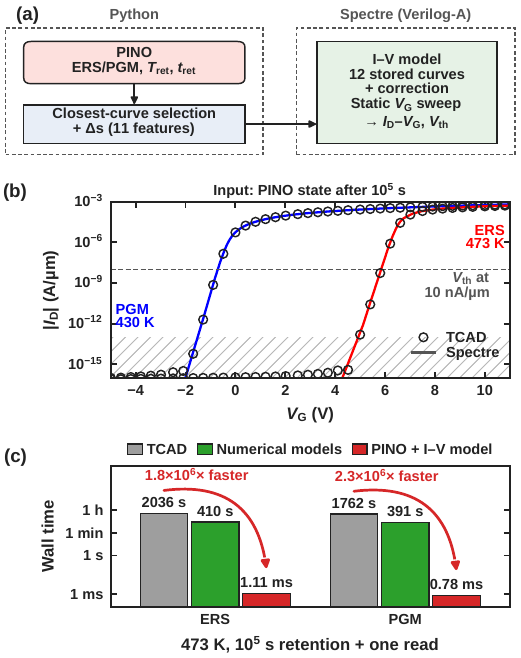}
\caption{Verilog-A implementation and prediction time. (a)~PINO and the stored-curve selection run in Python, and the I--V model, implemented in Verilog-A, computes the static transfer curve in Spectre at $\VD=50$~mV. (b)~TCAD and Spectre $\ID$--$\VG$ with PINO states after 10$^5$~s for ERS at 473~K and PGM at 430~K, from the training run with the largest $\Vth$ error. Hatching marks currents below the 10$^{-13}$-A/\um\ numerical floor. (c)~Wall time for 10$^5$-s retention plus one read at 473~K, with TCAD and the numerical models on a CPU and the combined model on one GPU.}
\label{fig:deploy}
\end{figure}

\subsection{Verilog-A Implementation in Spectre}
The trained I--V model and its 12 stored curves are implemented in Verilog-A~\cite{verilogams2014} for Cadence Spectre (version 24.1). PINO remains in Python, which selects the closest stored curve and passes its index and the 11 values of $\Delta\mathbf{s}$ to the Verilog-A model, as shown in Fig.~\ref{fig:deploy}(a). For all 80 validation curves, 60 with PINO states and 20 with TCAD states, including those in Fig.~\ref{fig:deploy}(b), the Verilog-A and Python currents differ by less than $10^{-13}$~decade at the 769 sampled gate voltages, with identical thresholds. The Spectre model therefore reproduces the Python predictions without error.

\subsection{Prediction Time versus TCAD}
TCAD and the numerical models run on an AMD Ryzen Threadripper PRO 5965WX CPU, whereas PINO and the I--V model run on one NVIDIA RTX A6000 GPU. For $10^5$-s retention plus one read at 473~K, this prediction is more than $10^6$ times faster than TCAD, as shown in Fig.~\ref{fig:deploy}(c). The GPU time is the median of 100 predictions, including the data transfer from the GPU. The GPU time excludes the one-time costs of generating TCAD training data, training the models, and initializing them on the GPU. For this gate stack, generating the training data takes about 10~h, mostly for TCAD and numerical-model read simulations. Training takes about 1.5~h for each PINO run and 5~min for the I--V model on the same GPU. After these one-time costs, ERS and PGM $\Vth$ at any retention time up to $10^5$~s and at each of the seven temperatures take about 1~ms per prediction, compared with about 30~min of TCAD retention and read simulation for each condition. This speed makes it practical to calculate $\Vth$ and MW versus retention time.

\section{Conclusion}
\label{sec:conclusion}

We developed a PINO that predicts the trap occupancies and polarization of an HZO/Al$_2$O$_3$/HZO FeNAND cell after retention, using TCAD trap capture--emission and polarization equations as training constraints. Trained on TCAD retention results up to $10^3$~s, with physics constraints applied up to $10^5$~s, PINO gives an ERS $\Vth$ MAE of 4.0~mV at 390 and 430~K after $10^4$ and $10^5$~s, compared with 1481.1~mV for data-only FNO. The physics constraints therefore supply the late-time information that the training results do not contain. The combined model gives ERS and PGM $\Vth$ MAEs of 7.1 and 6.8~mV in blind tests at 410 and 450~K and runs more than $10^6$ times faster than TCAD. The Verilog-A I--V model reproduces the Python transfer curves in Spectre for static single-cell read simulation. The framework supports rapid retention analysis in early-stage FeNAND gate-stack studies.

\section*{Acknowledgment}
This work was supported by Samsung Electronics (Award no. IO250304-12193-01) and by in-kind support from NVIDIA. The authors used Anthropic Claude Opus 5.5 for language and code editing. All results were reviewed by the authors.


\begin{thebibliography}{99}
\bibitem{yoon2022nand}
S. Yoon \emph{et al.}, \lq\lq{}Highly stackable 3D ferroelectric NAND devices: Beyond the charge trap based memory,\rq\rq{} in \emph{Proc. IEEE Int. Memory Workshop (IMW)}, 2022, pp.~1--4, doi: 10.1109/IMW52921.2022.9779278.
\bibitem{venkatesan2025scaling}
P. Venkatesan \emph{et al.}, \lq\lq{}Pushing the limits of NAND technology scaling with ferroelectrics,\rq\rq{} \emph{MRS Bull.}, vol.~50, no.~9, pp.~1094--1107, Sep. 2025, doi: 10.1557/s43577-025-00991-y.
\bibitem{gong2016retention}
N. Gong and T.-P. Ma, \lq\lq{}Why is FE--HfO$_2$ more suitable than PZT or SBT for scaled nonvolatile 1-T memory cell? A retention perspective,\rq\rq{} \emph{IEEE Electron Device Lett.}, vol.~37, no.~9, pp.~1123--1126, Sep. 2016, doi: 10.1109/LED.2016.2593627.
\bibitem{jeong_conf}
G. Jeong \emph{et al.}, \lq\lq{}Physics-informed AI accelerated retention analysis of ferroelectric vertical NAND: From day-scale TCAD to second-scale surrogate model,\rq\rq{} presented at the Int. Compact Model. Conf. (ICMC), Long Beach, CA, USA, Jul.~30--31, 2026, arXiv:2603.06881.
\bibitem{kim2025midil}
G. Kim \emph{et al.}, \lq\lq{}Middle interlayer engineered ferroelectric NAND flash overcoming reliability and stability bottlenecks for next-generation high-density storage systems,\rq\rq{} \emph{Adv. Sci.}, vol.~12, no.~40, Oct. 2025, Art. no.~e10155, doi: 10.1002/advs.202510155.
\bibitem{jeong2021bridging}
C. Jeong \emph{et al.}, \lq\lq{}Bridging TCAD and AI: Its application to semiconductor design,\rq\rq{} \emph{IEEE Trans. Electron Devices}, vol.~68, no.~11, pp.~5364--5371, Nov. 2021, doi: 10.1109/TED.2021.3093844.
\bibitem{wong2020tcadml}
H. Y. Wong \emph{et al.}, \lq\lq{}TCAD-machine learning framework for device variation and operating temperature analysis with experimental demonstration,\rq\rq{} \emph{IEEE J. Electron Devices Soc.}, vol.~8, pp.~992--1000, 2020, doi: 10.1109/JEDS.2020.3024669.
\bibitem{jang2023gnn}
W. Jang, S. Myung, J. M. Choe, Y.-G. Kim, and D. S. Kim, \lq\lq{}TCAD device simulation with graph neural network,\rq\rq{} \emph{IEEE Electron Device Lett.}, vol.~44, no.~8, pp.~1368--1371, Aug. 2023, doi: 10.1109/LED.2023.3290930.
\bibitem{popryho2026mesh}
L. Popryho, A. Sadeghi, and I. Partin-Vaisband, \lq\lq{}Mesh-native physics-informed graph surrogates for TCAD-in-the-loop design space exploration,\rq\rq{} in \emph{Proc. IEEE/ACM Int. Conf. Comput.-Aided Des. (ICCAD)}, 2026, to be published, arXiv:2609.02988.
\bibitem{lu2025pinn}
A. Lu, Y. F. Chau, and H. Y. Wong, \lq\lq{}Physics-informed neural network for predicting out-of-training-range TCAD solution with minimized domain expertise,\rq\rq{} in \emph{Proc. IEEE Electron Devices Technol. Manuf. Conf. (EDTM)}, 2025, pp.~1--3, doi: 10.1109/EDTM61175.2025.11040268.
\bibitem{jeong2026pinn}
G. Jeong, J. Kwak, M. Vadlamani, J. Lee, and S. Yu, \lq\lq{}Physics-informed neural network-assisted compact modeling for process variation in non-volatile capacitive crossbar arrays,\rq\rq{} in \emph{Proc. IEEE Int. Rel. Phys. Symp. (IRPS)}, 2026, pp.~1--6, doi: 10.1109/IRPS61424.2026.11499208.
\bibitem{li2020fno}
Z. Li \emph{et al.}, \lq\lq{}Fourier neural operator for parametric partial differential equations,\rq\rq{} in \emph{Proc. Int. Conf. Learn. Represent. (ICLR)}, 2021, arXiv:2010.08895.
\bibitem{li2024pino}
Z. Li \emph{et al.}, \lq\lq{}Physics-informed neural operator for learning partial differential equations,\rq\rq{} \emph{ACM/IMS J. Data Sci.}, vol.~1, no.~3, pp.~1--27, Sep. 2024, doi: 10.1145/3648506.
\bibitem{shon2025interlayer}
M. Shon \emph{et al.}, \lq\lq{}A comprehensive modeling of gate stack interlayer engineering for ferroelectric vertical NAND,\rq\rq{} in \emph{Proc. Device Res. Conf. (DRC)}, 2025, pp.~1--2, doi: 10.1109/DRC66027.2025.11105759.
\bibitem{venkatesan2024disturb}
P. Venkatesan \emph{et al.}, \lq\lq{}Disturb and its mitigation in ferroelectric field-effect transistors with large memory window for NAND flash applications,\rq\rq{} \emph{IEEE Electron Device Lett.}, vol.~45, no.~12, pp.~2367--2370, Dec. 2024, doi: 10.1109/LED.2024.3467210.
\bibitem{sdevice2024}
\emph{Sentaurus Device User Guide}, Version W-2024.09, Synopsys, Inc., Mountain View, CA, USA, Sep. 2024.
\bibitem{fritsch1984monotone}
F. N. Fritsch and J. Butland, \lq\lq{}A method for constructing local monotone piecewise cubic interpolants,\rq\rq{} \emph{SIAM J. Sci. Stat. Comput.}, vol.~5, no.~2, pp.~300--304, Jun. 1984, doi: 10.1137/0905021.
\bibitem{ni2018interlayer}
K. Ni \emph{et al.}, \lq\lq{}Critical role of interlayer in Hf$_{0.5}$Zr$_{0.5}$O$_2$ ferroelectric FET nonvolatile memory performance,\rq\rq{} \emph{IEEE Trans. Electron Devices}, vol.~65, no.~6, pp.~2461--2469, Jun. 2018, doi: 10.1109/TED.2018.2829122.
\bibitem{physicsnemo}
NVIDIA. \emph{PhysicsNeMo}. (2025). Version 1.3.0. Accessed: Oct.~13, 2026. [Online]. Available: \url{https://github.com/NVIDIA/physicsnemo}
\bibitem{verilogams2014}
\emph{Verilog-AMS Language Reference Manual}, Version 2.4.0, Accellera Systems Initiative, Napa, CA, USA, May 2014.
\end{thebibliography}
\end{document}